\documentclass[sigconf]{acmart}

\usepackage{amsmath}
\usepackage{algorithm}
\usepackage{algorithmic}
\usepackage{multirow}
\usepackage{array}
\usepackage{microtype}
\usepackage[caption=false,subrefformat=parens,labelformat=parens]{subfig}
\usepackage{acronym}

\usepackage{acmart-taps}

\usepackage{xcolor}

\acrodef{AI}{artificial intelligence}
\acrodef{NN}{neural network}
\acrodef{DNN}{deep neural network}
\acrodef{CIM}[CiM]{computation-in-memory}
\acrodef{NVM}{non-volatile memory}
\acrodefplural{NVM}[NVMs]{non-volatile memories}
\acrodef{SOTMRAM}[SOT-MRAM]{spin-orbit torque magnetic random-access memory}
\acrodef{MTJ}{magnetic tunnel junction}
\acrodef{LRS}{low-resistance state}
\acrodef{HRS}{high-resistance state}
\acrodef{VCMA}{voltage-controlled magnetic anisotropy}
\acrodef{MVM}{matrix-vector multiplication}
\acrodef{ID}{in-distribution}
\acrodef{OOD}{out-of-distribution}
\acrodef{BayNN}{Bayesian neural network}
\acrodef{BNN}{Bayesian neural network}
\acrodef{MC}{Monte Carlo}
\acrodef{MAP}{maximum a posteriori}
\acrodef{KFAC}{Kronecker-factored}
\acrodef{ECE}{Expected Calibration Error}

\hypersetup{
    colorlinks=true,
    linkcolor=blue,
    filecolor=magenta,
    urlcolor=blue,
    citecolor=blue,
    pdfauthor={},
    pdftitle={},
    pdfsubject={},
    pdfkeywords={},
}

\copyrightyear{2027}
\acmYear{2027}
\setcopyright{cc}
\setcctype{by}
\acmConference[ASPDAC '27]{32nd Asia and South Pacific Design Automation Conference}{January 25--28, 2027}{Tokyo, Japan}
\acmBooktitle{32nd Asia and South Pacific Design Automation Conference (ASPDAC '27), January 25--28, 2027, Tokyo, Japan}
\acmDOI{10.1145/3840404.3848345}
\acmISBN{979-8-4007-2923-2/2027/01}
\makeatletter
\renewcommand{\@titlefont}{\Huge\sffamily\bfseries\fontsize{\dimexpr\f@size pt-1pt\relax}{20pt}\selectfont}
\renewcommand{\@authorfont}{\normalsize\normalfont}
\renewcommand{\@affiliationfont}{\normalsize\normalfont}
\makeatother

\begin{document}

\title{\textbf{SURE-AI}: \textbf{S}ingle-pass \textbf{U}ncertainty Estimation for \textbf{R}eliable \textbf{E}dge \textbf{AI} Accelerators}

\author{Shanmukha Mangadahalli Siddaramu}
\orcid{0009-0008-9226-894X}
\affiliation{%
  \institution{Karlsruhe Institute of Technology}
  \city{Karlsruhe}
  \country{Germany}
}
\email{shanmukha.siddaramu@kit.edu}

\author{Johannes Reibold}
\orcid{0009-0001-4496-6830}
\affiliation{%
  \institution{Karlsruhe Institute of Technology}
  \city{Karlsruhe}
  \country{Germany}
}
\email{johannes.reibold@kit.edu}

\author{Kamel-Eddine Sadadou}
\orcid{0009-0006-1702-0413}
\affiliation{%
  \institution{UGA/CNRS/CEA, SPINTEC}
  \city{Grenoble}
  \country{France}
}
\email{kamel-eddine.sadadou@cea.fr}

\author{Jonathan Miquel}
\orcid{0009-0000-6429-6152}
\affiliation{%
  \institution{UGA/CNRS/CEA, SPINTEC}
  \city{Grenoble}
  \country{France}
}
\email{jonathan.miquel@cea.fr}

\author{Guillaume Prenat}
\orcid{0000-0003-4899-2101}
\affiliation{%
  \institution{UGA/CNRS/CEA, SPINTEC}
  \city{Grenoble}
  \country{France}
}
\email{guillaume.prenat@cea.fr}

\author{Lorena Anghel}
\orcid{0000-0001-9569-0072}
\affiliation{%
  \institution{UGA/CNRS/CEA, SPINTEC}
  \city{Grenoble}
  \country{France}
}
\email{lorena.anghel@cea.fr}

\author{Michael Hefenbrock}
\orcid{0000-0002-7583-2376}
\affiliation{%
  \institution{Karlsruhe Institute of Technology}
  \city{Karlsruhe}
  \country{Germany}
}
\email{michael.hefenbrock@kit.edu}

\author{Mehdi B. Tahoori}
\orcid{0000-0002-8829-5610}
\affiliation{%
  \institution{Karlsruhe Institute of Technology}
  \city{Karlsruhe}
  \country{Germany}
}
\email{mehdi.tahoori@kit.edu}

\renewcommand{\shortauthors}{Mangadahalli Siddaramu et al.}

\begin{abstract}

    Edge artificial intelligence systems require both efficient inference and reliable prediction.
    Existing Bayesian uncertainty methods provide reliable predictions, but they often rely on repeated inference passes or model ensembles, making them inapplicable for real-time safety-critical edge inference.
    This work proposes SURE-AI, a hardware-aware quantized framework for single-pass uncertainty estimation on multi-pillar spin-orbit torque magnetic
random-access memory-based \ac{CIM} accelerators.
    The framework estimates last-layer weight uncertainty using a Kronecker-factored (KFAC) Laplace approximation and obtains predictive uncertainty through linearized predictive inference.
    Network weights and KFAC factors are quantized to the conductance states and incorporate process- and voltage-induced conductance variation during estimation.
    The proposed framework is evaluated on a \ac{CIM}-based edge system with an ARM host processor, where it maintains stable uncertainty calibration under device variation and achieves uncertainty quality comparable to Deep Ensembles, while reducing area-delay-energy product by 14.6$\times$ over Monte Carlo Dropout and 9.1$\times$ over Deep Ensemble on ResNet-56.
\end{abstract}

\vspace{-0.2cm}

\maketitle
\acresetall
\vspace{-0.2cm}

\section{Introduction}

\Acp{DNN} are increasingly moving from cloud to edge platforms such as autonomous vehicles, medical sensors, and drones, where decisions must be made locally under strict latency, energy, and memory budgets. Edge \ac{AI} therefore requires both efficient inference and reliable predictions~\cite{Fan2022BayesNNOptimizations, nemani2023uncertainty,Ahmed2024TinyDeepEnsemble}.
For efficient edge inference, \ac{CIM} architectures based on \acp{NVM} reduce costly data movement between memory and compute units~\cite{Papistas2021AnalogMVM,Jung2022MRAMCrossbar,You2025MRAMBNNCIM}. Among emerging \ac{NVM} technologies, \ac{SOTMRAM} is attractive because it combines non-volatility, high endurance, fast operation, and low power consumption~\cite{Cai2022SelectiveMultipillarSOTMRAM,luo2022performance,Ray2025SOTMRAMTechnology}. Multi-pillar \ac{SOTMRAM} further enables analog \ac{MVM} by representing \ac{DNN} weights as multi-level conductance states
~\cite{Yang2026ParallelWritingMTJ,Doevenspeck2021MultipillarSOTMRAM,Gupte2026MultibitSpintronicSynapses}.

Efficiency alone is not sufficient for safety-critical edge \ac{AI}. Once deployed in physical world, models encounter \ac{OOD} inputs that differ from the training data. Conventional \acp{DNN} produce overconfident predictions under such inputs, even when their outputs are wrong~\cite{Fan2022BayesNNOptimizations,Daxberger2022LaplaceRedux,nemani2023uncertainty}. Therefore, requires uncertainty estimation along accurate classification, allowing the system to identify when a prediction should not be trusted~\cite{Ahmed2022SpintronicBinaryBNN,Ahmed2023SpinDrop,Ahmed2023SpinBayes,Lu2022SOTMRAMBNNCoDesign,Ahmed2024TinyDeepEnsemble,You2025MRAMBNNCIM}. 
\Acp{BayNN} provide a principled way to represent parameter uncertainty by placing a distribution over network parameters and integrating over it to obtain predictive distributions~\cite{jospin2022hands}.
Unfortunately, exact inference for \acp{BayNN} is intractable. Practical uncertainty-estimation methods therefore rely on approximations. Recent \ac{CIM} implementations have mainly used \ac{MC}-Dropout, stochastic weights, and Deep Ensembles~\cite{Ahmed2024TinyDeepEnsemble,Ahmed2023SpinDrop,You2025MRAMBNNCIM,Fan2022BayesNNOptimizations,Enciso2025BNNAccelerator}. Although effective, these methods are poorly matched to resource-constrained edge devices, as repeated stochastic passes increase latency and energy, making them difficult to reconcile with real-time in safety-critical edge inference, while ensemble methods multiply model storage and memory traffic. 

This motivates an uncertainty-estimation approach that uses a single network evaluation with low-precision computation.
To this end, the Laplace approximation provides a Gaussian approximation to the weight posterior, while linearized predictive inference enables uncertainty estimation without repeated predictive sampling~\cite{Daxberger2022LaplaceRedux}.
However, conventional implementations use floating-point arithmetic and are not designed for efficient execution on analog \ac{CIM} architectures. \textbf{SURE-AI} adapts this approach to multi-level \ac{SOTMRAM} \ac{CIM} through quantized weights and posterior factors, device-aware evaluation, and analog-digital co-design.

The main contributions of this work are:
\begin{itemize}
    \item An analog-digital co-design that maps quantized network weights and Laplace \ac{KFAC} factors to \ac{SOTMRAM} conductances and efficiently distributes uncertainty-estimation operations across analog and digital domains.
    \item A full-stack evaluation with an ARM host demonstrating stable calibration under device variation and 14$\times$ and 9$\times$ lower area-delay-energy product than \ac{MC}-Dropout and Deep Ensemble, respectively, on ResNet-56/CIFAR-100.
\end{itemize}

\section{Background and Related Work} \label{sec:back}

\subsection{Bayesian Neural Networks}
\Acp{BayNN} quantify predictive uncertainty by placing probability distributions over \ac{NN} weights~\cite{jospin2022hands}.
Given the training data $\mathcal{D}$, the Bayesian approach first defines a posterior distribution $p(\mathbf{w}\mid\mathcal{D})$ over plausible network weights, where Bayesian evidence play a central role in model selection
~\cite{lotfi2022bayesian}.
In a second step, the predictive distribution for a new input $\mathbf{x}$ is obtained by marginalizing the network likelihood obtained from model inference over the  posterior,
\aptLtoX{$ p(\mathbf{y}\mid \mathbf{x}, \mathcal{D})=
\int p(\mathbf{y}\mid \mathbf{x}, \mathbf{w})
p(\mathbf{w}\mid \mathcal{D})\,d\mathbf{w}.
$}{$
\label{eq:posterior_predictive}
p(\mathbf{y}\mid \mathbf{x}, \mathcal{D})
=
\int p(\mathbf{y}\mid \mathbf{x}, \mathbf{w})
p(\mathbf{w}\mid \mathcal{D})\,d\mathbf{w}.
$}
Here, the likelihood $p(\mathbf{y}\mid \mathbf{x}, \mathbf{w})$ models the observational uncertainty.
Finally, the integral combines predictions over plausible weight configurations.
\textbf{This creates two roadblocks because exact computation of both the weight posterior and the posterior predictive distribution is intractable for \acp{DNN}}~\cite{lakshminarayanan2017simple}. So practical \ac{BayNN} rely on approximations such as variational inference and \ac{MC}-Dropout or other means of estimating uncertainty, like Deep Ensembles~\cite{Fan2022BayesNNOptimizations, Daxberger2022LaplaceRedux}. \ac{MC}-Dropout extends dropout regularization by randomly deactivating neurons during inference and estimating uncertainty from multiple stochastic forward passes~\cite{Ahmed2023SpinDrop}. Deep Ensembles train multiple independently models and combine their predictions to capture model uncertainty~\cite{lakshminarayanan2017simple}. 
Although these approaches are effective, but require repeated inference or multiple model copies, increasing latency, energy, and memory cost. 

\begin{figure}[b]
\centering
\vspace{-0.6cm}
\includegraphics[width=0.85\columnwidth, trim=0 60 0 60]{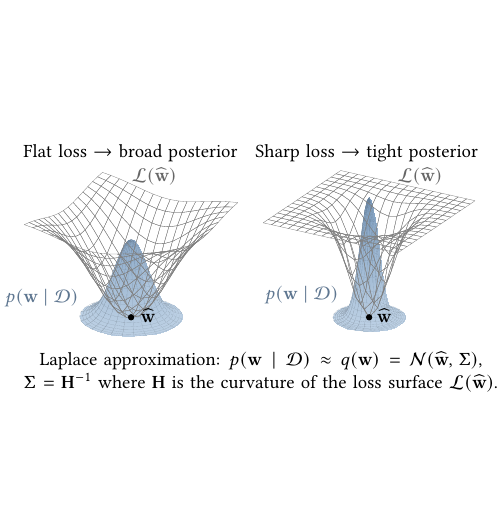}
\caption{Laplace approximation of the weight posterior around the learned weights $\widehat{\mathbf{w}}$. The curvature of the loss given by Hessian $\mathbf{H}$ determines the spread of the posterior.}
\vspace{-0.6cm}
\Description{Two loss surfaces illustrate the relationship between curvature and posterior width. A flat minimum produces a broad Gaussian weight posterior, whereas a sharp minimum produces a narrow posterior centered at the learned weights.}
\label{fig:laplace_concept}
\end{figure}

\subsection{The Laplace Approximation}
To bypass the first roadblock, the Laplace approximation maps the intractable weight posterior $p(\mathbf{w}\mid\mathcal{D})$ to a Gaussian distribution
\begin{equation}
q(\mathbf{w}) = \mathcal{N}\!\left(\widehat{\mathbf{w}},
\left(\mathbf{H}+\lambda \cdot \mathbf{I}\right)^{-1}\right),
\end{equation}
where $\widehat{\mathbf{w}}$ represents the learned weights and $\mathbf{H} := \left.\nabla_{\mathbf{w}}^2 \mathcal{L}(\mathbf{w})\right|_{\mathbf{w}=\widehat{\mathbf{w}}}$ denotes the Hessian of the loss function evaluated at $\widehat{\mathbf{w}}$~\cite{Daxberger2022LaplaceRedux}.
Specifically, $\widehat{\mathbf{w}}$ becomes the mean, while the covariance matrix is expressed through the curvature of the loss landscape (Fig.~\ref{fig:laplace_concept}). The dampening term $\lambda \cdot \mathbf{I}$ ensures the positive-definiteness for $\mathbf{\Sigma}$.
For feasibility in case of large networks, $p(\mathbf{w}\mid\mathcal{D})$ may be only estimated for a subset of the layers (e.g., last layer only), and several approximations of the covariance matrix, such as low rank, or Kronecker-factored approximate curvature~\cite{Daxberger2022LaplaceRedux,eschenhagen2023kronecker}. This reduces the computational burden and shown to provide competitive uncertainty estimates.

\subsection{Linearized Predictive Inference}
To address the second bottleneck without multi-pass sampling, the posterior predictive distribution $p(\mathbf{y}\mid \mathbf{x}, \mathcal{D})$ is approximated using a linearized predictive model~\cite{immer2021improving,george2018fast}. Since the approximation $q(\mathbf{w})$ to $p(\mathbf{w}\mid\mathcal{D})$ is Gaussian, the logit distribution of the network can be approximated as Gaussian by linearizing the logit function using a first-order Taylor expansion around the learned weights $\widehat{\mathbf{w}}$~\cite{immer2021improving}:
\begin{equation}
    \vspace{-0.1cm}
\mathbf{f}_{\mathbf{w}}(\mathbf{x})
\approx
\mathbf{f}_{\widehat{\mathbf{w}}}(\mathbf{x})
+
\mathbf{J}(\mathbf{x})(\mathbf{w}-\widehat{\mathbf{w}}).
\vspace{-0.1cm}
\end{equation}
Here, $\mathbf{f}_{\widehat{\mathbf{w}}}(\mathbf{x})$ is the logits produced by the $\widehat{\mathbf{w}}$, and $\mathbf{J}(\mathbf{x})=\nabla_{\mathbf{w}}\mathbf{f}_{\mathbf{w}}(\mathbf{x})|_{\widehat{\mathbf{w}}}$ is the Jacobian of the logits with respect to the weights. Substituting this linearized model in $p(\mathbf{y}\mid\mathbf{x},\mathcal{D})$ gives an analytical Gaussian approximation over the logits, $\mathbf{z}$,
\vspace{-0.1cm}
\begin{equation}\label{eq:predictive}
p(\mathbf{z}\mid\mathbf{x},\mathcal{D})
\approx
\mathcal{N}(\mathbf{z};\boldsymbol{\mu}_{\mathbf{z}},\boldsymbol{\Sigma}_{\mathbf{z}}),
\quad
\boldsymbol{\mu}_{\mathbf{z}}=\mathbf{f}_{\widehat{\mathbf{w}}}(\mathbf{x}),
\quad
\boldsymbol{\Sigma}_{\mathbf{z}}=\mathbf{J}(\mathbf{x})\boldsymbol{\Sigma}\mathbf{J}(\mathbf{x})^{T}.
\vspace{-0.1cm}
\end{equation}
Here, $\boldsymbol{\Sigma}$ is posterior covariance of $q(\mathbf{w})$, 
$\mathbf{J}(\mathbf{x})$ describes which weight directions that affect the logits for the specific input $\mathbf{x}$. Their quadratic form gives the input-dependent logit uncertainty; larger logit variance indicates higher predictive uncertainty.

Together, the Laplace approximation and the linearized predictive model produce predictive probabilities without drawing weight samples, enabling single-pass uncertainty estimation.

\subsection{SOT-MRAM based \ac{CIM} Architecture}
Typical \ac{NVM}-based \ac{CIM} architecture is shown in Fig.~\ref{fig:multipillar_sotmram}, where each \ac{NVM} cell encodes network weights. In this work, we adopt multi-pillar \ac{SOTMRAM} \ac{NVM} due to its multi-level conductances and three-terminal geometry, which intrinsically decouples read and write paths~\cite{romdhane:hal-05620645, Doevenspeck2021MultipillarSOTMRAM}. This enables independent optimization of both operations and permits a thicker tunnel barrier, which increases the resistance of the device in the read path, limiting parasitic currents in crossbar arrays during inference. A conventional \ac{MTJ} has two resistance states, a \ac{LRS} when the magnetizations of the two ferromagnetic layers are parallel (P), and a \ac{HRS} when they are anti-parallel (AP). In a multi-pillar \ac{SOTMRAM} cell, several \ac{MTJ} pillars are placed on a shared SOT track and connected through a common electrode. 
Therefore, an $N$-pillar cell provides $N+1$ effective conductance states. For example, a four-pillar cell provides five states- 4P, 3P/1AP, 2P/2AP, 1P/3AP, and 4AP, forming a conductance ladder for low-precision analog \ac{CIM} mapping. Selective programming of these states is enabled by the position-dependent \ac{VCMA} effect  ~\cite{romdhane:hal-05620645, Doevenspeck2021MultipillarSOTMRAM}.

\begin{figure*}[t]

\vspace{-0.5cm}
\centering
\includegraphics[width=0.8\textwidth]{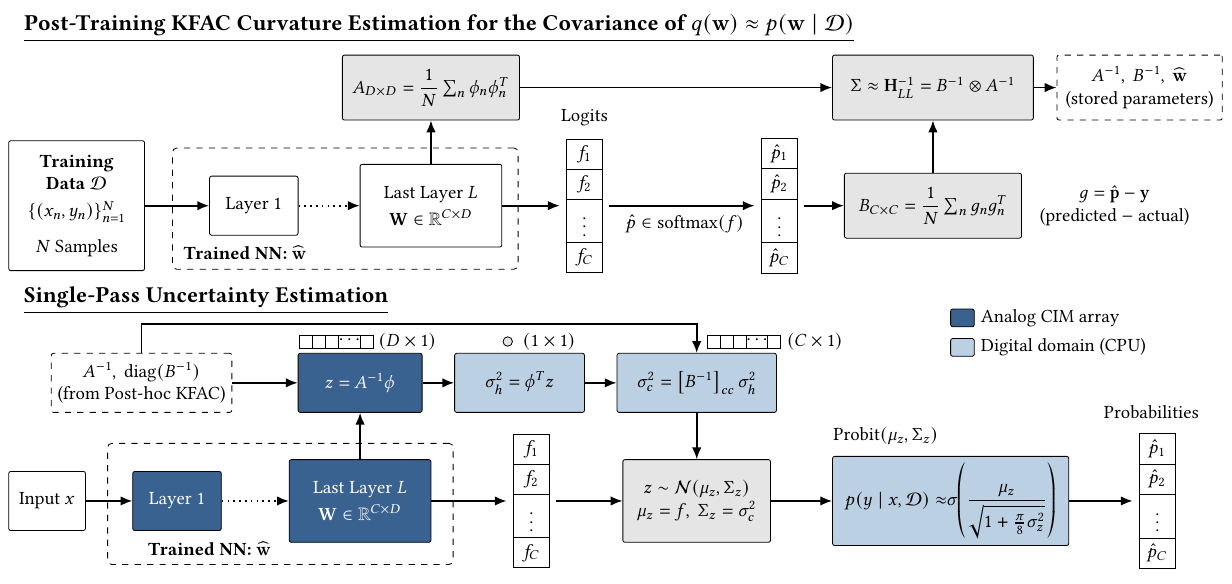}
\vspace{-0.3cm}
\caption{SURE-AI flow: The top row shows post-training KFAC posterior construction for the weights of the last layer, where the shaded blocks mark the extra steps beyond standard \ac{NN} training. The training set is passed through the trained network to collect final-layer features $(\phi)$ and output-side curvature terms $(g)$, which are averaged to form $\mathbf{A}$ and $\mathbf{B}$ matrices. 
The bottom row shows inference-time predictive mapping, where the logits and posterior variance $(\sigma_c)$ are computed first, and the final predictive probabilities are obtained through probit-based logit scaling. Matrix-vector operations are mapped to the analog \ac{CIM} domain, while scalar variance scaling and probit correction, softmax remain in the digital CPU domain.}
\vspace{-0.2cm}
\Description{Two-stage flow diagram for posterior construction and single-pass prediction. Training samples provide final-layer features and prediction residuals used to form feature-side and class-side curvature factors. At inference, the feature vector feeds parallel logit and posterior-projection paths. Their outputs yield class-wise predictive variances, followed by a probit correction and predictive probabilities. Matrix-vector projections use analog memory arrays; scalar and nonlinear processing uses the digital processor.}
\label{fig:laplace_imple}
\end{figure*}

\subsection{CiM Implementations of \acp{BayNN}}
Several \ac{CIM} implementations for point-estimate \acp{NN} address multi-level conductance, device reliability, and variation-aware mapping
\cite{Jung2022MRAMCrossbar,Gupte2026MultibitSpintronicSynapses,Doevenspeck2021MultipillarSOTMRAM,Cai2022SelectiveMultipillarSOTMRAM,luo2022performance,VanBeek2023MTJDegradation,Chowdhury2026DynAMap}. Prior Bayesian \ac{CIM} works mainly realize uncertainty by introducing stochasticity into the inference path. \ac{MC} Dropout implementations use stochastic dropout-mask generation, often with p-bit or MTJ-based modules, and average multiple stochastic forward passes; reported sample counts are application-dependent, with 10--30 passes used in prior studies~\cite{Ahmed2022SpintronicBinaryBNN,Ahmed2023SpinDrop,Ahmed2024SpatialSpinDrop}. Variational and Markov-chain MC-style accelerators sample Bayesian weights or activations using device stochasticity, memristor variability, or in-memory Gaussian random-number generation~\cite{Dalgaty2021MemristorMCMC,Lu2022SOTMRAMBNNCoDesign,Enciso2025BNNAccelerator}. Other works discretize learned posteriors into memory states and select posterior samples during inference~\cite{Ahmed2023SpinBayes,You2025MRAMBNNCIM}, or reduce ensemble overhead by sharing most network parameters across lightweight ensemble members~\cite{Ahmed2024TinyDeepEnsemble}. 
Although these approaches improve uncertainty estimation, their uncertainty quality still depends on repeated stochastic evaluations, random-number-generation hardware, additional stored samples, sample-selection circuitry, or multiple member predictions. This conflicts with edge \ac{CIM} accelerators, where the primary objective is to reduce latency, energy, and memory footprint under strict on-device resource budgets. This leaves open the problem of mapping a compact, non-sampling Bayesian approximation onto low-precision and variation-prone \ac{CIM} hardware.

\section{Proposed \textbf{SURE-AI} Methodology} \label{sec:method}

As discussed in Section~\ref{sec:back}, Laplace approximation combined with linearized predictive inference can provide single-pass uncertainty estimation. However, a direct implementation is still not suitable for resource-constrained \ac{CIM} hardware. For a network with $P$ trainable parameters, full Laplace requires storing and manipulating a $P\times P$ covariance matrix $(\mathbf{\Sigma})$, leading to $\mathcal{O}(P^2)$ storage and expensive matrix operations. Even when the approximation is restricted to the final classifier, a layer with $C$ output classes and $D$ input features contains $CD$ weights, giving a dense covariance $\Sigma$ of size $(CD)\times(CD)$. For example, a CIFAR-100 classifier with $D=512$ and $C=100$ would require a covariance with about 2.6 billion entries, far beyond the capacity of limited \ac{NVM} crossbar arrays. In addition, software Laplace assumes floating-point curvature and covariance representations, while \ac{NVM} crossbars operate with low-precision conductance states and are sensitive to process, voltage, and temperature variations\cite{Doevenspeck2021MultipillarSOTMRAM,mangadahalli2025temperature}. 
Therefore, SURE-AI combines established compact posterior representations with device-aware quantization and analog-digital execution to enable single-pass uncertainty estimation on CiM hardware.

\begin{figure*}[t]
    \vspace{-0.3cm}
\centering
\includegraphics[width=0.89\textwidth]{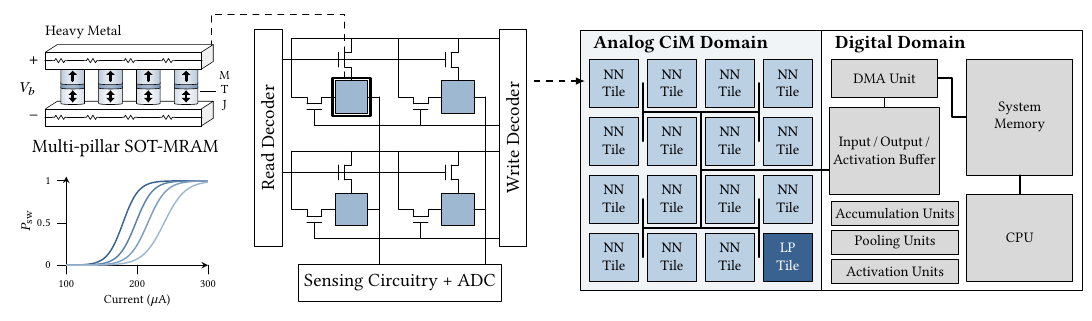}
\vspace{-0.4cm}
\caption{The hybrid analog/digital system architectur.
The \ac{CIM} domain is built from multi-pillar \ac{SOTMRAM} synaptic cells, in which four \ac{MTJ} pillars combine through a shared SOT track to produce five effective conductance states for weight representation.
The cells are arranged in a crossbar array to perform \ac{MVM} operations.
Multiple crossbars are combined to form an analog \ac{CIM} accelerator, which is connected to system memory through a DMA unit.
}
\Description{The diagram progresses from a four-pillar magnetic memory cell and its switching curves to a decoded crossbar and a heterogeneous computing system. The crossbar includes read and write decoders and sensing circuitry with analog-to-digital conversion. The system contains neural-network tiles and a posterior-projection tile, linked to buffers, digital accumulation, pooling and activation units, a direct memory access unit, system memory, and a central processor.}
\label{fig:multipillar_sotmram}
\vspace{-0.4cm}
\end{figure*}

To make single-pass uncertainty estimation practical for \ac{CIM}, the proposed SURE-AI framework applies four reductions. 
\begin{itemize}
\item First, it starts from a device-aware quantized \ac{NN} matched to the target conductance levels and variation model. 
\item Second, Bayesian uncertainty is restricted to the final classification layer, while the preceding layers act as deterministic feature extractors. 
\item Third, dense last-layer covariance $\Sigma$ is replaced by \Ac{KFAC} factors, reducing storage from $\mathcal{O}(C^2D^2)$ to $\mathcal{O}(C^2+D^2)$. 
\item Fourth, the posterior predictive distribution, $p(\mathbf{y}\mid\mathbf{x},\mathcal{D})$, is evaluated using linearized predictive inference followed by a probit approximation for classification.
\end{itemize}
These choices reduce memory and inference costs while preserving the uncertainty information needed for \ac{OOD} detection.

\subsection{Device-Aware Quantized Network}
SURE-AI starts from a device-aware quantized \ac{NN} whose weights are mapped to the conductance levels supported by the target multi-pillar \ac{SOTMRAM} device~\cite{Doevenspeck2021MultipillarSOTMRAM}. This follows established \ac{NVM}/\ac{CIM} training practice, where quantization-aware and variation-aware training incorporate device constraints and non-ideal conductance behavior into the optimization flow rather than treating them only as post-training perturbations (Algorithm details are not discussed in this article)~\cite{Doevenspeck2021MultipillarSOTMRAM,weller2021realization,liu2015vortex,chen2017accelerator,bi2023resist}.

\subsection{Final-Layer Bayesian Reduction}

As shown in Fig.~\ref{fig:laplace_imple}, SURE-AI restricts Bayesian uncertainty to the final classification layer $\mathbf{L}$ of size ${C\times D}$ of the trained network~\cite{Daxberger2022LaplaceRedux, ritter2018scalable}. The input first passes through the quantized point-estimate NN backbone, which acts as a feature extractor and produces the feature vector $\boldsymbol{\phi}$. The Bayesian posterior is then constructed only for the final-layer weights. This reduces the Bayesian parameter space from the full network to the $C\times D$ classifier weights, while still capturing uncertainty in the classifier decision boundary~\cite{Daxberger2022LaplaceRedux}. In the inference path of Fig.~\ref{fig:laplace_imple}, this choice separates computation into a standard feature/logit path and an additional posterior-variance path that computes $\mathbf{\Sigma_z}$ for uncertainty estimation.

\subsection{Kronecker-Factored Posterior Compression}
As mentioned earlier, he posterior covariance $\Sigma$ of the final layer, obtained from the last-layer Hessian curvature matrix $(\mathbf{H}_{\mathrm{LL}})$, is still too large to store and compute directly because it scales quadratically with the number of classifier weights. SURE-AI therefore uses a \ac{KFAC} curvature approximation to represent $\mathbf{H}_{\mathrm{LL}}$ using two smaller factors as $
\mathbf{H}_{\mathrm{LL}} \approx \mathbf{B}\otimes\mathbf{A}
$~\cite{ritter2018scalable, botev2017practical, heskes2000natural}.
Here, $\mathbf{A}\in\mathbb{R}^{D\times D}$ captures correlations between the $D$ input features of the final layer, while $\mathbf{B}\in\mathbb{R}^{C\times C}$ captures correlations between the $C$ output classes. 
This factorization also avoids forming the full last-layer Jacobian described in Eq.~\eqref{eq:predictive}, since the relevant input-side quantity reduces to the feature vector $\boldsymbol{\phi}$. To estimate the \ac{KFAC} factors, the training data is forward-passed through the trained quantized network. For each sample, the final-layer input feature vector $\boldsymbol{\phi}_n$ is collected, and the output-side curvature term $\mathbf{g}_n$ is computed from the classifier residual -- difference between the predicted probability vector and the one-hot target label. The feature-side factor $\mathbf{A}$ is then obtained by averaging $\boldsymbol{\phi}_n\boldsymbol{\phi}_n^T$, while the class-side factor $\mathbf{B}$ is obtained by averaging $\mathbf{g}_n\mathbf{g}_n^T$ over the training set.
For inference, the output logits are computed $\mathbf{\mu}_\mathbf{z}$, which provides the mean of the predictive logit distribution. The class-wise logit variance from Eq.~\eqref{eq:predictive} becomes $\left[\mathbf{B}^{-1}\right]_{cc} \boldsymbol{\phi}(\mathbf{x})^{T} \mathbf{A}^{-1} \boldsymbol{\phi}(\mathbf{x})$.  
The KFAC factors estimated from the quantized \ac{NN} are initially represented in floating point. They are mapped to the supported conductance levels using symmetric uniform per-tensor quantization with abs-max scaling and round-to-nearest.
\enlargethispage{10pt}
\subsection{Probit Predictive Approximation}
After the class-wise logit variance $(\sigma_c^2)$ is computed, SURE-AI converts the Gaussian logit uncertainty into predictive probabilities using a probit-style approximation~\cite{Daxberger2022LaplaceRedux}. This approximation is lightweight, requires only class-wise scaling of the deterministic logits, and is well suited for classification tasks. For each class $c$, the scaling factor is
$
\kappa_c =
\frac{1}{\sqrt{1+\frac{\pi}{8}\sigma_c^2}},
$ and $
p(\mathbf{y}\mid \mathbf{x})
=
\mathrm{softmax}(\boldsymbol{\kappa}\odot\mathbf{f}).
$
Here, $\left[\mathbf{B}^{-1}\right]_{cc}$ denotes the $c$-th diagonal element of $\mathbf{B}^{-1}$, and $\boldsymbol{\kappa}\odot\mathbf{f}$ denotes element-wise scaling of the logits. Larger predictive variance reduces $\kappa_c$, flattening the softmax output and increasing uncertainty. 

\section{Hybrid CiM System Architecture}

\begin{figure*}[t]
    \vspace{-0.2cm}
    \centering
    \includegraphics[width=0.99\textwidth]{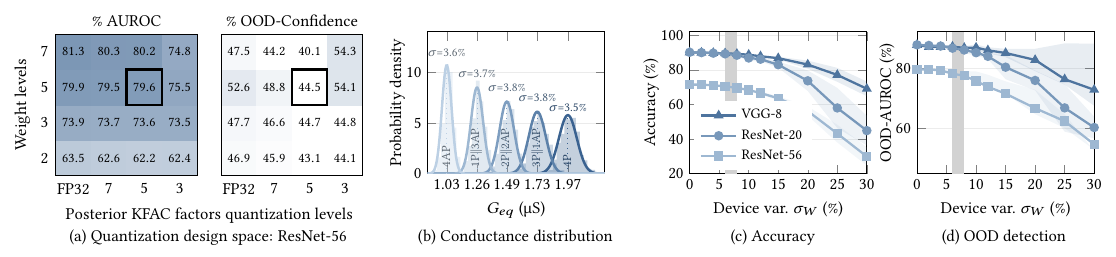}
    \vspace{-0.3cm}
    \caption{ (a) AUROC and OOD-Confidence under quantization of weights and \ac{KFAC} factors, where the selected 5-level operating point is highlighted. (b) Simulated 5-level multi-pillar \ac{SOTMRAM} conductance distribution. (c) Accuracy and (d) AUROC under increasing conductance variation, showing that the evaluated networks tolerate the inherent device variation.}
    \Description{Four panels summarize quantization and conductance-variation sensitivity. Heatmaps compare out-of-distribution detection performance and confidence across weight and posterior-factor precision settings, with the five-level choice outlined. Five conductance distributions show state-dependent spread. Accuracy and detection curves for three networks remain relatively stable at low variation and decline as variation increases.}
    \label{fig:quant_cond_dev_combined}
    \vspace{-0.4cm}
\end{figure*}

Fig.~\ref{fig:multipillar_sotmram} shows the hybrid analog/digital system architecture used to execute the proposed inference flow. The system is built around a CPU/memory subsystem augmented with an analog \ac{CIM} accelerator.
This reflects a typical edge system, where software runs on the general purpose CPU and computation-heavy \acp{NN} require an accelerator. The accelerator contains local buffers for inputs, outputs, and intermediate activations, while data movement between system memory and the accelerator buffer is handled through a DMA unit.
\ac{CIM} domain follows a hierarchical organization with multi-level \ac{SOTMRAM} crossbar arrays as the basic compute blocks \cite{luo2022performance}.
These crossbars store conductance-encoded operands and perform \ac{MVM} operations.
Operations that are not naturally suited to analog crossbars are assigned to the digital domain: activation functions, tiled-array partial-sum accumulation, and pooling are performed by digital functional units, while the CPU schedules accelerator execution and handles pre- and post-processing steps such as normalization. The computations specific to the proposed inference flow are mapped according to the operation type.
The quantized feature-side posterior factor $\mathbf{A}^{-1}$ is programmed into \ac{SOTMRAM} crossbars because the posterior projection $\mathbf{z}=\mathbf{A}^{-1}\boldsymbol{\phi}$ is a \ac{MVM}.
The quantized class-side factor $\mathbf{B}^{-1}$ is stored and used in the digital path because it is used for scaling multiplications, non an \ac{MVM}.
The remaining scalar and nonlinear operations, including $\boldsymbol{\phi}^{T}\mathbf{z}$, probit correction, softmax computation, and entropy-based uncertainty scoring, are performed in the digital path.
This partition keeps high-cost, low-precision matrix operations inside the \ac{CIM} fabric while assigning lightweight, but high-precision, post-processing to digital logic and the CPU.

\section{Experimental Setup and Results} \label{sec:results}

\subsection{Simulation Setup}

\begin{table}
\centering

\caption{Summary of simulation setup.}
\vspace{-0.2cm}
\label{tab:simulation_setup}
\footnotesize
\begin{tabular}{p{0.16\columnwidth}p{0.76\columnwidth}}
\toprule
\multicolumn{2}{l}{\textbf{Device Setup}} \\
\midrule
Device & Multi-pillar \ac{SOTMRAM} cell simulated with Verilog-A/Cadence. \ac{MTJ}: MgO $1.48\,\mathrm{nm}$, radius $25\,\mathrm{nm}$, RA $=$ $4\,\mathrm{k}\Omega\,\mu\mathrm{m}^{2}$. \\
\addlinespace
SOT track & Tungsten track: $160\,\mu\Omega\,\mathrm{cm}$, $3.5\,\mathrm{nm}$ thick, $190\,\mathrm{nm}$ wide. Length and resistance scale as $N \times 0.2\,\mu\mathrm{m}$ and $500N~\Omega$. \\
\midrule
\multicolumn{2}{l}{\textbf{System Architecture}} \\
\midrule
\addlinespace
\ac{CIM} & NeuroSim~\cite{read2026neurosim, peng2019neurosim}, $22\,\mathrm{nm}$ LSTP, $32\times32$ sub-arrays, \texttt{cellBit = 5}, 7-bit DAC/ADC, \ac{SOTMRAM} crossbars and peripherals. \\
\addlinespace
CPU & gem5~\cite{Binkert2011gem5, Lowe-Power2020gem5-20}/McPAT~\cite{Li2009McPAT} ARM MinorCPU, $100\,\mathrm{MHz}$, $22\,\mathrm{nm}$ LSTP.\\
\midrule
\multicolumn{2}{l}{\textbf{Evaluation Setup}} \\
\midrule
\addlinespace
Baselines & Quantized point-estimate \ac{NN}, \ac{MC}-Dropout with 10 stochastic forward passes, and Deep Ensembles with 3 and 5 models. \\
\addlinespace
Workloads & ResNet-20 and VGG-8 for CIFAR-10, ResNet-56 for CIFAR-100. \\
\addlinespace
\ac{OOD} datasets& Textures, CIFAR-100/TinyImageNet, SVHN, corrupted, and rotated , Gaussian and uniform noise \\
\bottomrule.
\end{tabular}
\vspace{-0.6cm}
\end{table}

The simulators as well as the device, architecture, and baseline configuration used throughout the evaluation are shown in Table~\ref{tab:simulation_setup}.
Multi-pillar \ac{SOTMRAM} device-level conductance statistics are extracted from Verilog-A/ Cadence simulations and propagated through NeuroSim-based \ac{CIM} evaluation.
The device stability over a wide temperature range is supported by electrically controlled interlayer magnetic coupling, where Joule-heating-induced anisotropy modulation creates distinct P/AP switching windows~\cite{Yang2026ParallelWritingMTJ}.

The postprocessing operations performed on the CPU are implemented as optimized C++ kernels.
For SURE-AI, the dot product $\boldsymbol{\phi}^{T}\mathbf{z}$ is computed using integer arithmetic because both operands are derived from ADC outputs and can be stored as 8-bit values.
Because the result of the dot product has higher precision, the remaining operations must be performed using floating point arithmetic.
Communication between the accelerator buffer and system memory goes through the DMA as shown in Fig.~\ref{fig:multipillar_sotmram}.
The transfer of the feature vector $\boldsymbol{\phi}$, logits, and posterior-factor output is modeled as stalls at the beginning of each C++ kernel.
Since these vectors are small compared to the activation traffic between \ac{CIM} arrays, the resulting data-movement overhead remains small. For the sampling-based baseline approaches, CPU postprocessing applies softmax to each inference output and averages the resulting distributions.
In this case, the exponential functions used in softmax have low-precision ADC outputs as input, which means they can be implemented using a lookup table.
For simplicity and generality, the comparison uses idealized implementations of \ac{MC}-Dropout and Deep Ensembles, ignoring the possible overhead of generating random numbers for Dropout or the increased memory traffic from running multiple models simultaneously.

\begin{table*}[t]
\centering
\vspace{-0.2cm}
\caption{Uncertainty quality comparison across evaluated CNN workloads. For each metric column, the best values are bold. Proposed SURE-AI framework improves uncertainty quality over the standard point-estimate \ac{NN} and \ac{MC}-Dropout across the evaluated workloads, while approaching Deep Ensemble behavior without ensemble storage or repeated model evaluation.}
\label{tab:uncertainty_cnn}
\vspace{-0.3cm}
\scriptsize
\setlength{\tabcolsep}{2.2pt}
\resizebox{\textwidth}{!}{%
\begin{tabular}{lccccc ccccc ccccc}
\toprule
& \multicolumn{5}{c}{\textbf{ResNet-20 / CIFAR-10}}
& \multicolumn{5}{c}{\textbf{ResNet-56 / CIFAR-100}}
& \multicolumn{5}{c}{\textbf{VGG-8 / CIFAR-10}} \\
\cmidrule(lr){2-6}\cmidrule(lr){7-11}\cmidrule(lr){12-16}
\textbf{Method}
& Acc $\uparrow$ & ID conf & \ac{OOD} conf $\downarrow$ & ECE $\downarrow$ & AUROC $\uparrow$
& Acc $\uparrow$ & ID conf & \ac{OOD} conf $\downarrow$ & ECE $\downarrow$ & AUROC $\uparrow$
& Acc $\uparrow$ & ID conf & \ac{OOD} conf $\downarrow$ & ECE $\downarrow$ & AUROC $\uparrow$ \\
\midrule
Point Estimate \ac{NN}
& 90.21 & 94.97 & 77.58 & 4.89 & 86.28
& 71.43 & 80.16 & 58.81 & 8.73 & 76.22
& 90.08 & 93.39 & 75.89 & 3.31 & 83.82 \\
\ac{MC}-Dropout ($T=10$)
& 90.37 & 93.25 & 72.33 & 2.98 & 86.37
& 71.95 & 76.03 & 53.23 & 4.22 & 76.41
& 89.03 & 91.08 & 71.35 & 1.98 & 85.85 \\
Ensemble ($M=3$)
& 92.24 & 92.69 & 62.88 & 1.07 & 90.25
& 75.27 & \textbf{74.99} & 46.88 & 1.59 & 80.39
& 91.73 & \textbf{91.91} & 61.23 & \textbf{0.96} & 88.87 \\
Ensemble ($M=5$)
& \textbf{92.66} & \textbf{92.28} & \textbf{61.42} & \textbf{0.63} & \textbf{90.69}
& \textbf{76.25} & 73.85 & 44.86 & 2.51 & \textbf{81.41}
& \textbf{91.83} & 91.42 & \textbf{60.76} & 1.02 & \textbf{89.34} \\

\midrule
Proposed SURE-AI
& 90.18 & 89.57 & 64.71 & 1.64 & 88.69
& 71.63 & 71.34 & \textbf{44.52} & \textbf{1.08} & 79.61
& 90.06 & 90.11 & 64.37 & 1.12 & 87.71 \\
\bottomrule
\end{tabular}
}
\vspace{-0.2cm}
\end{table*}

\begin{figure*}
\centering
\vspace{-0.3cm}
\includegraphics[width=0.95\textwidth]{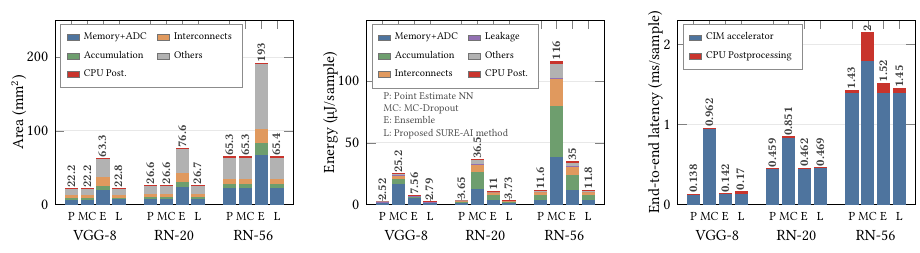}
\vspace{-0.3cm}
\caption{Hardware cost comparison across Bayesian inferences under the pipelined \ac{CIM} evaluation. SURE-AI remains close to the point-estimate \ac{NN} in area-energy-latency, while \ac{MC}-Dropout increases energy through repeated stochastic inference and the 3-member Deep Ensemble increases area and energy through replicated model storage and evaluation.}
\Description{Three bar-chart panels compare area, energy per sample, and end-to-end latency for VGG-8, ResNet-20, and ResNet-56. Each workload includes a point-estimate network, Monte Carlo dropout, a deep ensemble, and SURE-AI. Stacks separate accelerator components and processor postprocessing. SURE-AI is close to the point-estimate baseline, dropout primarily increases energy and latency, and the ensemble increases area and energy.}
\label{fig:uq_ppa_stacked}
\vspace{-0.3cm}
\end{figure*}

\subsection{Quantization Results}
Fig.~\ref{fig:quant_cond_dev_combined}(a) evaluates the quantization design space for SURE-AI by jointly varying the model-weight precision and the \ac{KFAC} posterior-factor precision. The heatmap reports AUROC and Confidence computed from predictive entropy. AUROC measures the percentage of ranking separation between \ac{ID} and \ac{OOD} samples, rather than the absolute entropy values: 100\% indicates perfect separation and 50\% corresponds to random chance. Confidence is the average maximum softmax probability: for \ac{ID} samples, it should be close to the accuracy of the trained model, while for \ac{OOD} samples, lower confidence indicates that the model is less certain about unfamiliar data. The reported AUROC and OOD-confidence values are averaged over all evaluated \ac{OOD} datasets. The results show that model-weight precision dominates the quantization behavior, reducing the model weights to 3 or 2 levels produces larger AUROC degradation. Although 2-level weights can show lower \ac{OOD} confidence, this alone is not sufficient because the entropy ranking between \ac{ID} and \ac{OOD} samples is degraded. In contrast, \ac{KFAC} posterior-factor quantization has a smaller effect because SURE-AI mainly changes the predictive distribution through probit-based logit scaling. Coarser posterior factors perturb the variance-driven logit scaling and therefore change confidence values, but they often preserve the entropy ordering between \ac{ID} and \ac{OOD} samples, so AUROC remains relatively stable. However, the 3-level posterior-factor setting degrades AUROC for the higher-precision weight (7-levels) settings because the coarse posterior grid can over- or under-scale the variance correction for individual samples, disturbing the entropy ranking. Based on the combined requirement of high AUROC and low \ac{OOD} confidence, the 5-level operating point is selected for both model weights and posterior factors.

Fig.~\ref{fig:quant_cond_dev_combined}(b) shows the simulated conductance distribution of the selected 5-level multi-pillar \ac{SOTMRAM} device. The extracted conductance states show state-dependent standard deviation ranging from 3\% to 5\% of the corresponding conductance level. For each network, weights are quantized to this 5-level conductance precision, and training is performed with the device-variation model extracted from the multi-pillar \ac{SOTMRAM} simulations~\cite{Doevenspeck2021MultipillarSOTMRAM,weller2021realization}. Fig.~\ref{fig:quant_cond_dev_combined}(c) and (d) show the resulting accuracy and AUROC under increasing conductance variation. Across the evaluated networks, both accuracy and AUROC remain stable within the practical 6--8\% device-variation range, and the networks tolerate variation up to roughly 12--15\% before degradation becomes more visible. 
This confirms that SURE-AI preserves \ac{OOD} detection quality at the selected 5-level quantization point and device-variation.

\subsection{Uncertainty Estimation Quality}
Table~\ref{tab:uncertainty_cnn} compares the evaluated uncertainty estimation approaches. In addition to AUROC and confidence, \ac{ECE} is reported to evaluate \ac{ID} calibration. \Ac{ECE} groups predictions into confidence bins and averages the difference between bin accuracy and bin confidence; lower ECE indicates better calibration. For, ResNet-56/CIFAR-100, standard point-estimate \ac{NN} inference is strongly overconfident, achieving 71.43\% accuracy but 80.16\% \ac{ID} confidence, with 8.73\% ECE. Laplace reduces this overconfidence by bringing \ac{ID} confidence down to 71.34\%, close to its 71.63\% accuracy, and lowers ECE to 1.08\%. It also improves over \ac{MC}-Dropout in \ac{OOD} confidence, and slightly surpasses the 5-member Deep Ensemble. Deep Ensembles still give higher AUROC points compared to Laplace.
 Overall, SURE-AI improves uncertainty quality over the standard point-estimate \ac{NN} and \ac{MC}-Dropout across the evaluated workloads, while approaching Deep Ensemble behavior without ensemble storage or repeated model evaluation.

Fig.~\ref{fig:uq_ppa_stacked} reports area, energy, and latency for each uncertainty method with the proposed evaluation framework.
Although Deep Ensembles commonly use 5-members, the hardware comparison uses the 3-member setting to give the ensemble baseline a favorable cost point. For ResNet-56/CIFAR-100, SURE-AI nearly matches the standard point-estimate \ac{NN} in area-latency-energy. In contrast, \ac{MC}-Dropout with 10 forward passes keeps area close to the point-estimate \ac{NN}, but increases energy by roughly $10\times$ because each stochastic pass performs another \ac{CIM} inference; latency does not increase by the same factor due to pipelined execution. The 3-member ensemble requires about $3\times$ larger area and $3\times$ higher energy because three model copies are stored and evaluated. In terms of area-delay-energy product, SURE-AI reduces cost by 14.6$\times$ compared with \ac{MC} Dropout and 9.1$\times$ compared with the 3-member ensemble on ResNet-56/CIFAR-100.

\section{Conclusion} \label{sec:conclusion}

This work presented SURE-AI, a hardware-aware single-pass uncertainty estimation framework for \ac{SOTMRAM} \ac{CIM} accelerators. SURE-AI combines quantized \ac{KFAC} Laplace approximation with probit predictive inference to avoid repeated stochastic inference. The framework maintains stable uncertainty behavior under process- and voltage-induced device variation, while the multi-pillar SOT-MRAM device supports wide-temperature operation through its device physics. SURE-AI achieves uncertainty quality close to Deep Ensembles on most workloads and reduces area-delay-energy product by 14.6$\times$ over \ac{MC} Dropout and 9.1$\times$ over a 3-member Deep Ensemble on ResNet-56/CIFAR-100. Future work will explore moving more of the uncertainty computation into the analog \ac{CIM} domain, reducing digital post-processing overhead and enabling more tightly integrated Bayesian inference in \ac{NVM} accelerators.

\begin{acks}
    This work was supported by the German Research Foundation (DFG) through the CIMware project (TA782/46) and jointly by DFG and the French National Research Agency (ANR) through the RESPINGREEN project (TA782/52).
\end{acks}

\bibliographystyle{ACM-Reference-Format}

\end{document}